\documentclass[lettersize,journal]{IEEEtran}
\usepackage{textcomp}
\usepackage{stfloats}
\usepackage{url}
\usepackage{subcaption}
\usepackage{verbatim}
\usepackage{graphicx}
\usepackage{blindtext}
\usepackage{algorithm}
\usepackage{algorithmicx}
\usepackage{algpseudocode}
\usepackage{array}
\usepackage{amssymb}
\newtheorem{proposition}{Proposition}
\usepackage{stfloats}
\usepackage{url}
\usepackage{verbatim}
\usepackage{xcolor}
 
\usepackage{multirow}
\usepackage{graphicx}
\usepackage{tikz}
\usepackage{pgfplots}
\usepgfplotslibrary{groupplots}
\usetikzlibrary{arrows.meta,positioning,calc,backgrounds}
\usetikzlibrary{shapes}
\usetikzlibrary{patterns}
\usepgfplotslibrary{groupplots}
\usetikzlibrary{fit}
\usetikzlibrary{patterns}
\pgfplotsset{compat=1.18} % works well with TeX Live 
\usepackage{amsmath}
\usepackage[table]{xcolor}
\usepackage{booktabs}
\usepackage{filecontents}

\begin{document}
%-------------------------------------------------------------------------------

%don't want date printed
\date{}

% make title bold and 14 pt font (Latex default is non-bold, 16 pt)
\title{CATA-KEY: Compromise-Aware Trust-Adaptive Authenticated Key Establishment Framework for Smart Grids}

\author{Muhammad~Asfand~Hafeez,
        Amna~Zafar,
        Kazi~Hassan~Shakib,
        and~Arslan~Munir,~\IEEEmembership{Senior~Member,~IEEE}%
%\thanks{Manuscript received XX XX, 2026. (Corresponding author: XXX.)}%
\thanks{M. A. Hafeez, A. Zafar and A. Munir are with the Department of EECS, Florida Atlantic University, Boca Raton, FL, USA (e-mail: mhafeez2024@fau.edu; azafar2025@fau.edu; arslanm@fau.edu).}%
\thanks{K. H. Shakib is with the Department of CS, Kansas State University, Manhattan, KS USA (e-mail: kshakib@ksu.edu).}
}

\maketitle

%-------------------------------------------------------------------------------
\begin{abstract}
%-------------------------------------------------------------------------------
Smart grid deployments require authenticated key establishment for millions of field devices that differ in computing power and in their risk of compromise. Existing authenticated key establishment schemes commonly rely on a fixed handshake for every node, which imposes the same cryptographic cost on trusted and suspicious nodes and offers no check independent of a node's standard long-term identity credential when that credential is compromised. In this paper, we present a compromise-aware, trust-adaptive authenticated key establishment framework (CATA-KEY) for smart grids. The server computes a trust score for each node from authentication results, network behavior, platform integrity, and meter-data validation and maps the node to one of four modes of operation: \(\mathsf{Resume}\) for high-trust nodes using ticket-based pre-shared key--elliptic curve Diffie-Hellman ephemeral (PSK-ECDHE) resumption, \(\mathsf{Full}\) for medium-trust nodes using certificate-authenticated signed ECDHE, \(\mathsf{Recovery}\) for suspicious nodes using an independent hardware-backed recovery credential stored in a secure element, and \(\mathsf{Quarantine}\) for low-trust nodes. The security analysis uses a model in which the attacker adaptively compromises nodes during protocol execution and exposes either the identity credential alone or the recovery credential as well. Under standard assumptions, the framework provides mutual authentication, authenticated key exchange (AKE) security, forward secrecy, replay resistance, and mode binding, and exposing only the identity credential does not allow impersonation in \(\mathsf{Recovery}\). The experimental results show that the local processing costs are 0.415~ms / 1.697~ms for \(\mathsf{Resume}\), 1.021~ms / 4.412~ms for \(\mathsf{Full}\), and 1.774~ms / 4.737~ms for \(\mathsf{Recovery}\) on the server/node, with corresponding communication overheads of 662~B, 807~B, and 955~B.  Furthermore, at the deployment level, under representative operating distributions of session attempts across the \(\mathsf{Resume}\), \(\mathsf{Full}\), \(\mathsf{Recovery}\), and \(\mathsf{Quarantine}\) modes, CATA-KEY effectively reduces authentication overhead by minimizing local computation costs and handshake payload sizes. Integration of CATA-KEY with the ANSI C12.22 communication protocol further demonstrates its efficiency and deployability within existing smart grid infrastructures.
\end{abstract}


\vspace{-3mm}
%-------------------------------------------------------------------------------
\section{Introduction}
%-------------------------------------------------------------------------------
\vspace{-2mm}
Smart grid technology has transformed the energy sector by improving distribution efficiency, enabling advanced monitoring, and strengthening control over power systems \cite{fang2011smart}. By integrating automation, sensing, analytics, and communication infrastructure, smart grids optimize energy use, reduce operational costs, and improve reliability across distributed networks \cite{bayindir2016smart}. However, interconnection of smart meters, concentrators, distributed energy resources, gateways, and back-end utility systems substantially expands the attack surface. The continuous exchange of sensitive operational data over heterogeneous links makes smart grids prime targets for cyberattacks~\cite{ghiasi2023comprehensive}.

Securing these exchanges requires authenticated key establishment, which each node repeats after every outage, link failure, and firmware update, and at every scheduled rekey. Given that U.S. utilities alone had about 119 million advanced meters installed in 2022~\cite{eia2022many}, the server side needs to run these handshakes for millions of nodes, including bursts when all nodes in an area reconnect at once after power is restored. Moreover, field devices are installed outside the utility's physical perimeter, and penetration tests have demonstrated meter spoofing and sensitive data extraction \cite{mclaughlin2010multi}, so some nodes may be compromised at any time. These conditions lead to four requirements that no existing design meets together. First, trusted nodes, which are the majority in normal operation, should not repeat certificate validation and signature verification in every session (R1). The protocols in~\cite{fouda2011lightweight, abbasinezhad2018design, abbasinezhad2019secure, ma2023anonymous} run the same handshake for every node, and TLS~1.3~\cite{dowling2021cryptographic} decides resumption by ticket validity rather than by the node's trust level. Second, an attacker who compromises a node can read every key stored in its software, including the identity key. Therefore, a suspicious node must authenticate with a second, independent key stored in secure hardware (R2). Adaptive designs~\cite{liu2017sedea} vary the authentication method but still verify the same identity key, so an attacker who holds that key passes every mode. Third, some nodes are falsely flagged as suspicious. If the server rejects such a node, it loses the node’s data; if it accepts, a compromised node lets the attacker in. Prior methods force this either/or choice. Instead, accept a suspicious node only after it proves possession of R2’s hardware-stored key, so falsely flagged nodes keep working while attackers with only a stolen identity key are blocked (R3). Fourth, a compromised node can report false information about itself, and a network attacker can modify handshake messages to move a node to a lower-cost mode. Therefore, the server must decide each node's mode using only evidence it collects itself, not what the node reports. The server must also tie the chosen mode to the session keys so that if anyone changes the mode in transit, the two sides derive different keys and the handshake fails (R4). Existing trust and anomaly-detection systems~\cite{bolgouras2024retina, dehalwar2022blockchain} compute trust scores, but they do not tie these scores to the session keys.

To meet these requirements, this paper presents a trust-adaptive authenticated key establishment framework for heterogeneous smart grid nodes (SGNs). The server computes a trust score for each node from evidence it collects and uses this score to select the node's authentication mode.

The main contributions of this work are as follows.
\begin{enumerate}

    \item We design the compromise-aware and trust-adaptive (CATA) framework, in which the server computes one trust score per node from four types of evidence: authentication outcomes, connection-retry patterns, firmware status, and meter-data validation alarms. The server collects all of this evidence to set the node's score (R4). The score update limits how much new evidence can change the score at once, weights old evidence less, and changes a node's mode only when the score passes a threshold by a fixed margin, keeping the mode stable.

    \item Within the CATA framework, we design an authenticated key establishment protocol whose mode is selected by the trust score. Its four modes differ in cost and in the credential the node must prove: \(\mathsf{Resume}\) uses ticket-based PSK-ECDHE for high-trust nodes (R1); \(\mathsf{Full}\) uses certificate-based signed ECDHE for medium-trust nodes; \(\mathsf{Recovery}\) requires a signature with an independent recovery key stored in secure hardware for suspicious nodes (R2, R3); and \(\mathsf{Quarantine}\) denies low-trust nodes. The three accepting modes share one four-message handshake, and the selected mode is tied to the session keys (R4).

    \item We provide a game-based formal security analysis in the presence of an adversary that can adaptively choose nodes to compromise during protocol execution. Our analysis establishes mutual authentication, authenticated key exchange (AKE) security, forward secrecy, replay resistance, and transcript/mode binding under standard cryptographic assumptions. It also shows that, in \(\mathsf{Recovery}\), an attacker who holds a node's identity key but not its recovery key, cannot impersonate that node to the server (R2).

    \item The experimental results indicate processing times of 0.415~ms / 1.697~ms for \(\mathsf{Resume}\), 1.021~ms / 4.412~ms for \(\mathsf{Full}\), and 1.774~ms / 4.737~ms for \(\mathsf{Recovery}\) on the server/SGN, with corresponding communication overheads of 662~B, 807~B, and 955~B. In addition, we evaluated the integration of the CATA framework into the ANSI C12.22 application layer to enable deployment within the current smart grid infrastructure.

\end{enumerate}

The remainder of the paper is organized as follows. Section~\ref{sec:lit} reviews related work and discusses the system and adversary model. Section~\ref{sec:meth} introduces the server side trust estimator and the proposed protocol. Section~\ref{sec:analysis} provides the formal security analysis. Section~\ref{sec:results} reports the implementation and evaluation results. Finally, Section~\ref{sec:conclusion} concludes the paper.

%%%%%%%%%%%%%%%%%%%%%%%%%%%%%%%%%%%%%%%%%%%%%%%%%%%%%%%%%%%%%%%%%%%%%%%%%%%%%%%%%%%%%%%%%%%%%%%%%%
\vspace{-2mm}
\section{Background and System Model}\label{sec:lit}

% ---------------------------------------------------------------------------
% Revised Section II-A (Literature Review) -- changes wrapped in \revtext{...}.
% New reference: rfc9334 (BibTeX entry in rfc9334.bib).
% ---------------------------------------------------------------------------

\subsection{Literature Review}

Smart grid deployments include advanced metering infrastructure (AMI), distribution automation, distributed energy resources, and substation communications, whose devices differ in computing power and remain in service for many years~\cite{fang2011smart, bayindir2016smart, ghiasi2023comprehensive}. Public key infrastructure (PKI) and symmetric cryptography provide device identity and data protection, but certificate validation, signature verification, revocation, and key rotation must then be repeated across all of these devices.

Prior work on smart grid authenticated key establishment (AKE) has focused on lightweight protocols between smart meters and service providers. Representative works include Fouda et al.'s early smart-meter protocol \cite{fouda2011lightweight}, ECC-based schemes by Abbasinezhad-Mood et al. \cite{abbasinezhad2018design, abbasinezhad2019secure}, and more recent protocols emphasizing efficiency, anonymity, and formal security \cite{garg2019secure, chai2023provably, ma2023anonymous}. Most of these protocols run one handshake for every node, regardless of its trust level. SEDEA \cite{liu2017sedea} varies encryption and authentication according to state-estimation results, but it still verifies the same identity credential.

Secure-channel standards already provide authentication paths with different costs \cite{ishaq2013ietf}. TLS~1.3 \cite{dowling2021cryptographic, rfc8446}, for example, combines certificate-authenticated ECDHE with PSK-based resumption in a transcript-bound key schedule. However, TLS~1.3 does not define when a server should move a node from resumption to a stronger check or deny it.

Trust and risk management have also been studied through behavioral scoring, anomaly detection, reputation mechanisms, and ledger-backed audit trails \cite{bolgouras2024retina, dehalwar2022blockchain}. These systems detect and record misbehavior, but they do not require a suspicious node to prove a credential that is independent of its identity key. Blockchain-based designs \cite{kaif2025blockchain} also add storage, latency, and coordination overhead. Privacy-preserving authentication and zero-knowledge techniques \cite{gabay2020privacy} hide a user's identity or prevent linking of sessions. This goal differs from ours, because a utility must authenticate each node by its identity.

Simply combining these approaches does not meet R1--R4, because the requirements depend on each other. Letting trusted nodes use a low-cost handshake (R1) is safe only if no one can move a node into that handshake by sending false reports or modifying messages (R4). Keeping a suspicious node connected (R3) is safe only if the node must also prove possession of its hardware-stored key (R2). Two examples show why combining existing tools fails. If TLS~1.3 is paired with a trust monitor, the server can refuse resumption to a flagged node, but its strongest remaining check is a full handshake with the identity key, which the attacker may already hold (R2). If admission relies on remote attestation~\cite{birkholz2023rfc}, the server gets hardware-based evidence, but it must request this evidence from every node, so trusted nodes also pay its cost (R1). CATA-KEY uses the same standard building blocks and adds a server-side trust score that decides, for each session, which mode a node must use.

%%%%%%%%%%%%%%%%%%%%%%%%%%%%%%%%%%%%%%%%%%%%%%%%%%%%%%%%%%%%%%%%%%%%%%%%%%%%%%%%%%%%%%%%%%%%%%%%%%
\vspace{-4mm}
\subsection{System and Threat Model}\label{sec:threat-model}

We consider a utility communication setting where a head-end server or substation gateway \(S\) establishes protected sessions with many nodes \(SGN_i\) (smart meters, RTUs, field sensors, DER controllers) over untrusted networks. The utility runs a certificate authority (CA) and an operator-assisted remediation workflow: the CA issues credentials, while operators handle revocation, quarantine release, firmware recovery, and other post-incident actions. Each \(SGN_i\) holds a standard long-term identity credential \((sk_i^{id}, pk_i^{id}, Cert_i^{id})\) and may also hold an independent hardware-backed recovery credential \((sk_i^{rec}, pk_i^{rec}, Cert_i^{rec})\) protected by a secure element such as TPM. The server stores its long-term credential \((sk_S, pk_S, Cert_S)\), a cookie key \(K_D\), and a ticket-protection key \(K_T\). After a successful \(\mathsf{Full}\) or \(\mathsf{Resume}\) session, the server can issue resumption state \((ticket_i, psk_i)\) to \(SGN_i\). The design assumes the identity and recovery credentials are independent: compromising \(sk_i^{id}\) does not compromise \(sk_i^{rec}\), and nodes without a valid recovery credential cannot use \(\mathsf{Recovery}\) mode. The protocol supports association, rejoin, scheduled rekey, and recovery workflows and runs at the application layer above utility communication stacks, not in real-time control loops.

We model the adversary \(\mathcal{A}\) as a probabilistic polynomial-time entity with full control of the channel between \(S\) and the SGNs. Thus, \(\mathcal{A}\) can eavesdrop, replay, delay, drop, reorder, fragment, and inject messages; interleave sessions; and attempt transcript splicing or downgrade attacks. \(\mathcal{A}\) can also adaptively compromise SGNs at two levels. In a Type-I compromise, \(\mathcal{A}\) learns the software-visible state of a node, including \(sk_i^{id}\), stored tickets or PSKs, and application state, but not \(sk_i^{rec}\). In a Type-II compromise, \(\mathcal{A}\) additionally bypasses hardware protection and obtains \(sk_i^{rec}\), so \(\mathsf{Recovery}\) mode then offers no cryptographic protection for that node. \(\mathcal{A}\) may further attempt to influence trust-driven actions by sending malformed messages, replaying stale tickets, inducing retry bursts, or triggering cyber-physical anomalies. It cannot directly set the trust score \(T_{i,t}\) or context flags \(\chi_{i,t}\), which the server computes from observable evidence and administrative state. We assume the utility CA, the server private key \(sk_S\), the ticket key \(K_T\), and the cookie key \(K_D\) remain uncompromised, and that certificate validation, revocation checking, and policy enforcement are correctly implemented on the server.

%%%%%%%%%%%%%%%%%%%%%%%%%%%%%%%%%%%%%%%%%%%%%%%%%%%%%%%%%%%%%%%%%%%%%%%%%%%%%%%%%%%%%
\begin{table}[t]
%\small
\centering
\caption{List of Notations.}
\label{tab:notations}
\setlength{\tabcolsep}{4pt}
\renewcommand{\arraystretch}{1.14}
\begin{tabular}{@{}p{0.15\columnwidth}p{0.80\columnwidth}@{}}
\toprule
\rowcolor{black!20}
\textbf{Notation} & \textbf{Description} \\
\midrule
$sk_i^{id}, pk_i^{id}$ & Long-term private and public keys for node $i$ \\
$Cert_i^{id}$ & Certificate binding node $i$ identity to public key \\
$sk_i^{rec}, pk_i^{rec}$ & Key pair for node $i$'s recovery credential \\
$Cert_i^{rec}$ & Certificate for node $i$'s recovery credential \\
$ticket_i$ & Resumption ticket issued by the server \\
$psk_i$ & Resumption pre-shared key \\
$sk_S,pk_S$ & Private and public keys of server \\
$Cert_S$ & Server certificate \\
$X_i$ & Ephemeral public key generated by node $i$ \\
$X_{i,t}$ & Hidden state of node $i$ at epoch $t$ \\
$Y$ & Ephemeral public key generated by the server \\
$Z_i$ & Shared secret derived from $x_iY$ \\
$h_i^{bind}$ & Binder key for ticket verification \\
$th_{i,1}$ & First transcript hash for the handshake \\
$cap_i$ & Supported capabilities for the client node $i$ \\
$e_i^{pol}, e_i^{fw}$ & Policy and firmware epoch for the ticket \\
$k_i^{bind}$ & Binding key for client verification \\
$HMAC_{k_D}$ & HMAC with key $k_D$ \\
$HMAC_{k_i^{cfin}}$ & HMAC for client side final key confirmation \\
$HMAC_{k_i^{sfin}}$ & HMAC for server side final key confirmation \\
$hs_i$ & Handshake secret derived using HKDF \\
$\sigma$ & Digital signature \\
$psk_i^{new}$ & New pre-shared key for resumption \\
$\sigma_S^{hello}$ & Server's hello signature in the handshake \\
$cookie_i$ & Cookie used for authentication in the handshake \\
$T_{i,t}$ & Trust score for node $i$ at epoch $t$ \\
$p_{i,t}$ & Probability of node $i$ being trusted at epoch $t$ \\
$L_{i,t}$ & Log-odds form of the trust score for node $i$ \\
$e_{i,t}$ & Evidence accumulated for node $i$ at epoch $t$ \\
$\rho$ & Decay factor for trust score update \\
$\eta$ & Sensitivity gain for trust update \\
\bottomrule
\end{tabular}
\vspace{-5mm}
\end{table}
%%%%%%%%%%%%%%%%%%%%%%%%%%%%%%%%%%%%%%%%%%%%%%%%%%%%%%%%%%%%%%%%%%%%%%%%%%%%%%%%%%%%%%%
\vspace{-3mm}
\section{Methodology}\label{sec:meth}

This section presents the CATA framework and the proposed authenticated key establishment protocol. Fig.~1 shows the components of CATA. The server combines four types of evidence into one trust score per node and uses this score to select one of four modes. The selected mode is hashed into the handshake transcript, so changing it during transit makes the handshake fail. A high-trust node with a valid ticket uses Resume, which avoids certificate validation and signatures. Other accepted nodes use Full, a certificate-based signed ECDHE handshake. A suspicious node moves to Recovery instead of being rejected, where it must sign the handshake with a recovery key that is stored in secure hardware and independent of its identity key. Revoked or low-trust nodes, and suspicious nodes without a recovery key, are placed in Quarantine. For example, a trusted meter that reconnects after an outage with a valid ticket uses Resume; the same meter uses Recovery after a firmware-integrity alarm; and the utility places it in Quarantine after revoking it. Table~I lists the notation used in this section.

\vspace{-4mm}
\subsection{Credentials and Architecture}

Each \(SGN_i\) is provisioned with a standard long-term identity credential \((sk_i^{id}, pk_i^{id}, Cert_i^{id})\), where \(Cert_i^{id}\) is issued under the utility PKI and binds the node identity \(ID_i\) to the public key \(pk_i^{id}\).In addition, a node may hold an independent hardware-backed recovery credential \((sk_i^{rec}, pk_i^{rec}, Cert_i^{rec})\), where \(sk_i^{rec}\) is generated and protected by a secure element, TPM, or TEE, and \(Cert_i^{rec}\) binds \(pk_i^{rec}\) to the same enrolled identity \(ID_i\). The recovery credential is cryptographically independent of the standard long-term identity credential and is used only when the node is considered suspicious. Finally, after a successful authenticated session, the server may issue a resumption pair \((ticket_i, psk_i)\), where \(ticket_i\) is an server-protected ticket and \(psk_i\) is the corresponding resumption secret stored by the SGN.

\begin{figure*}[t]
\centering
\begin{tikzpicture}[
    >=Stealth,
    font=\fontsize{7.8}{8.8}\selectfont,
    source/.style={
        draw=black!65, rounded corners=2.0pt, line width=0.82pt,
        fill=black!4, align=center,
        minimum width=2.52cm, minimum height=7.2mm,
        inner sep=1.9pt
    },
    trust/.style={
        draw=black!70, rounded corners=2.4pt, line width=0.92pt,
        fill=black!8, align=center,
        minimum width=4.12cm, minimum height=10.8mm,
        inner sep=2.1pt
    },
    decision/.style={
        draw=black!80, diamond, aspect=1.65, line width=0.88pt,
        fill=black!12, align=center,
        inner sep=1.35pt
    },
    Resume/.style={
        draw=black!70, rounded corners=2.0pt, line width=0.82pt,
        fill=black!6, align=center,
        minimum width=2.88cm, minimum height=7.2mm,
        inner sep=1.9pt
    },
    Full/.style={
        draw=black!70, rounded corners=2.0pt, line width=0.82pt,
        fill=black!10, align=center,
        minimum width=2.88cm, minimum height=7.2mm,
        inner sep=1.9pt
    },
    Recovery/.style={
        draw=black!70, rounded corners=2.0pt, line width=0.82pt,
        fill=black!14, align=center,
        minimum width=2.88cm, minimum height=7.2mm,
        inner sep=1.9pt
    },
    Quarantine/.style={
        draw=black!70, rounded corners=2.0pt, line width=0.82pt,
        fill=black!18, align=center,
        minimum width=2.88cm, minimum height=7.2mm,
        inner sep=1.9pt
    },
    fuse/.style={circle, draw=black!45, fill=white, line width=0.76pt,
        minimum size=4.25mm, inner sep=0pt, font=\bfseries\scriptsize},
    flow/.style={-Stealth, line width=0.9pt, draw=black!75},
    groupbg/.style={draw=black!12, fill=black!1, rounded corners=3.4pt, line width=0.55pt}
]

% Inputs
\node[source] (crypto) {\textbf{Cryptographic}\\Evidence};
\node[source, below=2.5mm of crypto] (net) {\textbf{Network / gateway}\\Evidence};
\node[source, below=2.5mm of net] (plat) {\textbf{Platform-integrity}\\Evidence};
\node[source, below=2.5mm of plat] (phys) {\textbf{Cyber-physical}\\Plausibility};

% Main pipeline
\coordinate (midnp) at ($(net)!0.5!(plat)$);
\node[fuse, right=25.0mm of midnp] (fusion) {$\Sigma$};
\node[trust, right=8mm of fusion] (trust) {\textbf{Server side Trust Estimator}};
\node[decision, right=8mm of trust] (decision) {\textbf{Admission}\\Action};

% Actions
\node[Resume, right=10.0mm of decision, yshift=15mm] (Resume) {\textbf{Resume}\\PSK-ECDHE};
\node[Full, right=10.0mm of decision, yshift=5mm] (Full) {\textbf{Full}\\Signed ECDHE};
\node[Recovery, right=10.0mm of decision, yshift=-5mm] (Recovery) {\textbf{Recovery}\\Independent credential};
\node[Quarantine, right=10.0mm of decision, yshift=-15mm] (Quarantine) {\textbf{Quarantine}\\Remediation};

% Background grouping
\begin{pgfonlayer}{background}
    \node[groupbg, fit=(crypto)(phys), inner sep=4.4pt] {};
    \node[groupbg, fit=(Resume)(Quarantine), inner sep=4.4pt] {};
\end{pgfonlayer}

% Flows from evidence to fusion
\draw[flow] (crypto.east) -- ++(14.5mm,0) |- ($(fusion.north)+(0,3.0mm)$) -- (fusion.north);
\draw[flow] (net.east) -- ++(12.25mm,0) |- ($(fusion.west)+(0mm,5mm)$) -- ([yshift=1.0mm]fusion);
\draw[flow] (plat.east) -- ++(12.25mm,0) |- ($(fusion.west)+(0,-5.0mm)$) -- ([yshift=1.0mm]fusion);
\draw[flow] (phys.east) -- ++(14.5mm,0) |- ($(fusion.south)+(0,-3.0mm)$) -- (fusion.south);

% Main pipeline flow
\draw[flow] (fusion.east) -- (trust.west);
\draw[flow] (trust.east) -- (decision.west);

% Decision outputs
\draw[flow] (decision.north east) |- (Full.west);
\draw[flow] (decision.north) |- (Resume.west);
\draw[flow] (decision.south east) |- (Recovery.west);
\draw[flow] (decision.south) |- (Quarantine.west);

\end{tikzpicture}
\vspace{-2mm}
\caption{Proposed CATA framework showing the actions selected from the computed trust score.}
\label{fig:trust_adaptive_arch}
\vspace{-5mm}
\end{figure*}
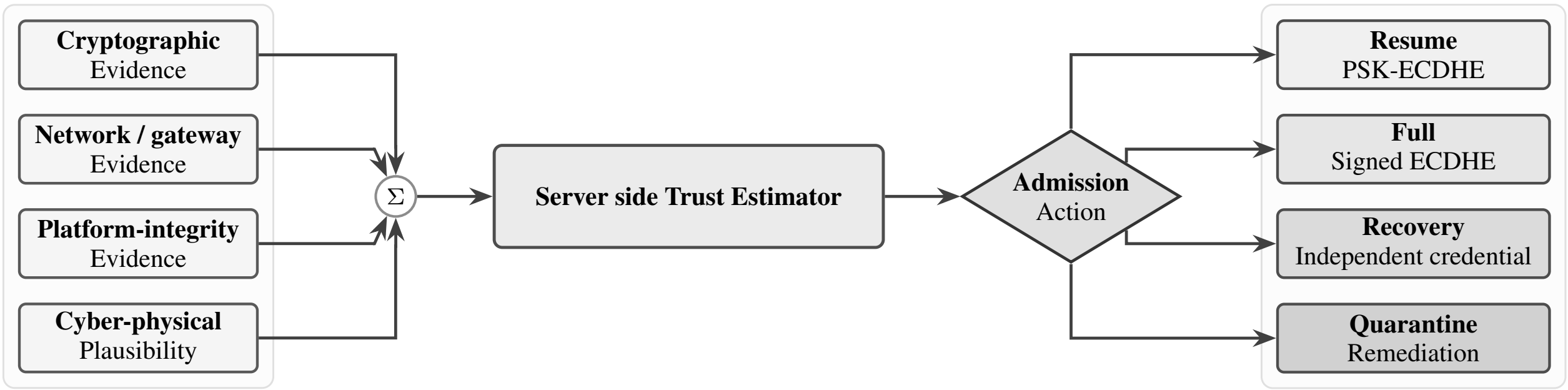

The server maintains a long-term credential \((sk_S, pk_S, Cert_S)\). For all accepted sessions, it uses ephemeral Diffie--Hellman key exchange to ensure forward secrecy even if long-term keys are later compromised. As shown in Fig.~\ref{fig:trust_adaptive_arch}, the server collects observable evidence to compute a trust score and, based on that score, selects one of four modes of operation: \(\mathsf{Resume}\), \(\mathsf{Full}\), \(\mathsf{Recovery}\), or \(\mathsf{Quarantine}\).

%-----------------------------------------------------------------%
\vspace{-2mm}
\subsection{Trust Estimation and Action Selection}

Trust is computed on the server side from the server-observable behavior of each \(SGN_i\). In the interaction epoch \(t\), the server constructs the observation vector
\[
\mathbf{o}_{i,t}
=
\big(
o^{\text{cryptographic}}_{i,t},
o^{\text{network}}_{i,t},
o^{\text{platform}}_{i,t},
o^{\text{physical}}_{i,t}
\big),
\]
where $\mathbf{o}_{i,t}$ aggregates four classes of server-observable evidence for node $SGN_i$ at the interaction epoch $t$. Specifically, $o^{\text{cryptographic}}_{i,t}$ denotes cryptographic evidence, including the results of authentication and key establishment checks observed by the server, such as certificate-validation results, signature-verification results, ticket-validation status, freshness checks and other transcript-consistency successes or failures. In addition, $o^{\text{network}}_{i,t}$ denotes network and gateway evidence, including abnormal retry behavior, rate-limit violations, bursty reconnection patterns, delayed responses, and other timing anomalies visible at the server. Moreover, $o^{\text{platform}}_{i,t}$ denotes evidence of platform integrity, including firmware version and freshness status, secure-element or trusted-hardware status, and attestation results indicating whether the device platform remains in an expected trustworthy state. Finally, $o^{\text{physical}}_{i,t}$ denotes measurement-consistency evidence, such as meter-data validation failures and bad-data flags, indicating whether the node's reported measurements agree with the grid's physical state.

Let the hidden state of node \(i\) at epoch \(t\) be denoted by \(X_{i,t}\in\{\mathsf{trusted},\mathsf{compromised}\}\). The server maintains the posterior trust probability
\[
p_{i,t} \triangleq \Pr\big[X_{i,t} = \mathsf{trusted} \,\big|\, \mathbf{o}_{i,0:t}\big],
\qquad
T_{i,t} \triangleq 100\,p_{i,t}\in[0,100],
\]
where \(\mathbf{o}_{i,0:t}\) represents the sequence of observations associated with node \(i\) from epoch \(0\) through epoch \(t\). The scalar \(T_{i,t}\) is thus a normalized trust score expressed on a \([0,100]\) scale.

For instance, if up to epoch \(t\) the server observes valid cryptographic verifications, nominal retry dynamics, recent firmware or attestation evidence, and the absence of meter-validation alarms for \(SGN_i\), it may infer a posterior trust probability of \(p_{i,t}=0.88\). In this case, the resulting trust score is \(T_{i,t}=100p_{i,t}=88\), which quantitatively reflects a high likelihood that the node resides in the \(\mathsf{trusted}\) state.

To obtain a simple recursive update, we express trust in log-odds form:
\[
L_{i,t} \triangleq \log\!\left(\frac{p_{i,t}}{1-p_{i,t}}\right).
\]
At each epoch, the server aggregates per-signal evidence as
\[
e_{i,t} \triangleq \sum_j w_j\,\ell_j(o_{i,t}^{(j)}),
\]
where \(\ell_j(\cdot)\) is the log-likelihood contribution of the signal \(j\), and \(w_j\) is the corresponding weight defined by utility. To prevent any single epoch from having excessive influence, the accumulated evidence is clipped as \( \bar e_{i,t} = \mathrm{clip}_{[-E_{\max}, E_{\max}]}(e_{i,t}).\)

Trust is then updated online using a bounded log-odds filter:
\begin{align}
L_{i,t+1} &= (1-\rho)\,L_{i,t} + \eta\,\bar e_{i,t}, \label{eq:trust_update_new}\\
p_{i,t+1} &= \sigma(L_{i,t+1}), \qquad
T_{i,t+1}=100\,p_{i,t+1}, \label{eq:trust_score_new}
\end{align}
where \(\rho\in(0,1]\) is the decay factor, \(\eta>0\) is the gain in sensitivity, and \(\sigma(z)=1/(1+e^{-z})\). The following proposition shows that the log-odds state remains bounded under bounded evidence.

\begin{proposition}
If \(|\bar e_{i,t}|\le E_{\max}\) for all \(t\) and \(\rho\in(0,1]\), then
\[
|L_{i,t}|
\le
(1-\rho)^t |L_{i,0}| + \frac{\eta E_{\max}}{\rho}.
\]
\end{proposition}

The bound follows directly from \eqref{eq:trust_update_new} by recursion. Thus, clipping limits the impact of any single epoch, while decay prevents stale history from dominating indefinitely.

Trust alone is not the only input to admission control. Let
\[
\chi_{i,t}
=
\big(
\chi^{\mathrm{ticket}}_{i,t},
\chi^{\mathrm{rev}}_{i,t},
\chi^{\mathrm{susp}}_{i,t},
\chi^{\mathrm{rec}}_{i,t}
\big)
\]
denote the server side context flags, where \(\chi^{\mathrm{ticket}}_{i,t}=1\) indicates that \(SGN_i\) holds a valid \texttt{normal} resumption ticket whose expiry and epoch fields match the current server state, \(\chi^{\mathrm{rev}}_{i,t}=1\) indicates revocation or administrative blocking, \(\chi^{\mathrm{susp}}_{i,t}=1\) indicates a hard suspicion override, for example due to a severe anomaly or repeated malformed authentication, and \(\chi^{\mathrm{rec}}_{i,t}=1\) indicates that a fresh hardware-backed recovery credential is enrolled and not revoked.

The server selects the mode of operation \(a_{i,t} = g(T_{i,t},\chi_{i,t}) \in \{\mathsf{Resume}, \mathsf{Full}, \mathsf{Recovery}, \mathsf{Quarantine}\},\) using thresholds \(\tau_Q<\tau_R<\tau_F\) and hysteresis \(\delta>0\):
\begin{equation}
\small
g(T,\chi)=
\begin{cases}
\mathsf{Quarantine}, &
\chi^{\mathrm{rev}}=1 \ \vee\ T<\tau_Q-\delta,\\[1mm]
\mathsf{Recovery}, &
(\chi^{\mathrm{susp}}=1 \ \vee\ T<\tau_R-\delta)\ \wedge\ \chi^{\mathrm{rec}}=1,\\[1mm]
\mathsf{Quarantine}, &
(\chi^{\mathrm{susp}}=1 \ \vee\ T<\tau_R-\delta)\ \wedge\ \chi^{\mathrm{rec}}=0,\\[1mm]
\mathsf{Resume}, &
T\ge \tau_F+\delta \ \wedge\ \chi^{\mathrm{ticket}}=1,\\[1mm]
\mathsf{Full}, &
\text{otherwise}.
\end{cases}
\label{eq:action_selection}
\end{equation}

Thus, high-trust nodes with valid tickets are assigned to \(\mathsf{Resume}\), medium-trust nodes follow \(\mathsf{Full}\), suspicious nodes are escalated to \(\mathsf{Recovery}\), and low-trust or non-recoverable nodes are placed in \(\mathsf{Quarantine}\).

%-------------------------------------------------------------------%
\vspace{-2mm}
\subsection{Proposed Handshake Structure and Key Schedule}

\begin{figure*}[t]
\centering
\begin{tikzpicture}[
    >=Stealth,
    partyL/.style={
        draw=teal!60!black, fill=teal!8, rounded corners, thick,
        minimum width=3.0cm, minimum height=7mm, font=\bfseries
    },
    partyR/.style={
        draw=blue!60!black, fill=teal!8, rounded corners, thick,
        minimum width=3.0cm, minimum height=7mm, font=\bfseries
    },
    life/.style={dashed, gray!70},
    msg/.style={->, thick},
    mlabel/.style={font=\scriptsize, align=center},
    note/.style={
        draw=gray!70, rounded corners, thick,
        fill=gray!8, align=left,
        font=\scriptsize, inner sep=3pt,
        text width=5.1cm
    },
    foot/.style={
        draw=gray!70, rounded corners, thick,
        fill=gray!8, align=left,
        font=\scriptsize, inner sep=3pt,
        text width=15.7cm
    }
]

\node[partyL] (C) at (0,0) {$SGN_i$};
\node[partyR] (S) at (11,0) {Server $S$};

\draw[life] (0,-0.45) -- (0,-8);
\draw[life] (11,-0.45) -- (11,-8);

\draw[msg] (0,-0.75) -- (11,-0.75)
node[midway, above, mlabel] {$m_1$: ClientInit};

\node[note, anchor=north west] at (1.0,-1.0) {%
\(ID_i,\ X_i=x_iG,\ n_i,\ \widetilde{ticket}_i,\ cap_i\)\\
\(\widetilde{ticket}_i=\bot\) if no ticket is available.
};

\draw[msg] (11,-2.35) -- (0,-2.35)
node[midway, above, mlabel] {$m_2$: ModeSelect};

\node[note, anchor=north east] at (10.0,-2.55) {%
\(a_i,\ Y=yG,\ n_S,\ cookie_i,\ policy_i,\ \mathrm{aux}_S(a_i)\)\\
If \(a_i=\mathsf{Quarantine}\), the server returns a deny message here and stops.
};

\draw[msg] (0,-4.35) -- (11,-4.35)
node[midway, above, mlabel] {$m_3$: ClientAuth};

\node[note, anchor=north west] at (1.0,-4.65) {%
\(cookie_i,\ \mathrm{auth}_i(a_i),\ Finished_C\)
};

\draw[msg] (11,-5.75) -- (0,-5.75)
node[midway, above, mlabel] {$m_4$: ServerFinish};

\node[note, anchor=north east] at (10.0,-6.05) {%
\(\Gamma_i=(ticket_i^{new}, \nu_i, scope_i, exp_i)\) or \(\Gamma_i=\bot\),\\
\(Finished_S\)
};

\node[foot, anchor=north] at (5.5,-7.25) {%
\(\mathrm{aux}_S(\mathsf{Resume})=\varnothing\),
\quad
\(\mathrm{aux}_S(\mathsf{Full})=\mathrm{aux}_S(\mathsf{Recovery})=(Cert_S,\sigma_S^{hello})\).\\
\(\mathrm{auth}_i(\mathsf{Resume})=(ticket_i,binder_i)\),
\quad
\(\mathrm{auth}_i(\mathsf{Full})=(Cert_i^{id},\sigma_i^{id})\),
\quad
\(\mathrm{auth}_i(\mathsf{Recovery})=(Cert_i^{id},Cert_i^{rec},\mu_i,\sigma_i^{rec})\).\\
Here \(\mu_i\) denotes a platform-state claim (e.g., firmware digest, attestation summary, or secure-element security epoch).
};

\end{tikzpicture}
\vspace{-2mm}
\caption{Proposed handshake protocol. The trust-selected mode of operation determines the server side auxiliary data \(\mathrm{aux}_S(a_i)\), the SGN authentication payload \(\mathrm{auth}_i(a_i)\), and the ticket policy.}
\label{fig:common_handshake}
\vspace{-3mm}
\end{figure*}
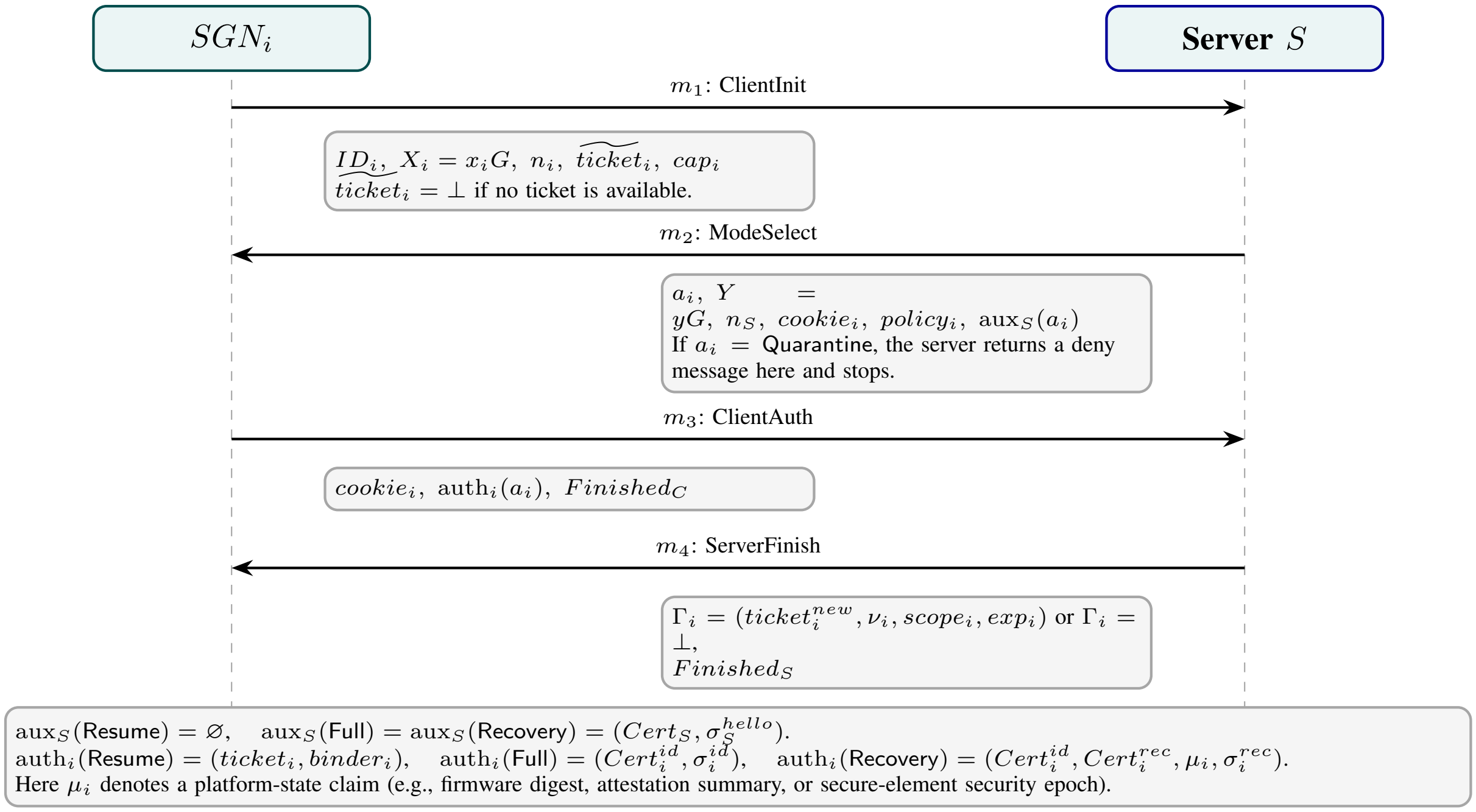

Fig.~\ref{fig:common_handshake} illustrates the proposed handshake protocol, initiated by \(SGN_i\), which is completed in two round trips. The protocol uses the same message flow across the \(\mathsf{Resume}\), \(\mathsf{Full}\) and \(\mathsf{Recovery}\) modes; only the server side auxiliary data \(\mathrm{aux}_S(a_i)\), the client authentication payload \(\mathrm{auth}_i(a_i)\) and the ticket policy depend on the selected mode.

\paragraph{Message \(m_1\) (ClientInit)}
\(SGN_i\) samples an ephemeral scalar \(x_i\), computes \(X_i=x_iG\), samples a fresh nonce \(n_i\), and sends
\[
m_1=(ID_i,\ X_i,\ n_i,\ \widetilde{ticket}_i,\ cap_i),
\]
where \(\widetilde{ticket}_i\) is a previously issued ticket candidate or \(\bot\). If the \(\mathsf{Resume}\) mode is selected, the same ticket is authenticated in \(m_3\). The field \(cap_i\) advertises supported ciphersuites, ECDHE groups, and the availability of a hardware-backed recovery credential.

\paragraph{Message \(m_2\) (ModeSelect):}
Upon receiving \(m_1\), the server first validates \(X_i\) and computes \( a_i=g(T_{i,t},\chi_{i,t}). \)
If \(a_i=\mathsf{Quarantine}\), the server immediately returns \(m_2^{\mathrm{deny}}=(\mathsf{Quarantine}, reason_i, retry_i, rem_i)\) and no key material is derived. Otherwise, the server samples an ephemeral scalar \(y\), computes \(Y=yG\), samples a fresh nonce \(n_S\), and determines \(policy_i\), which encodes the selected ciphersuite, ticket scope, and the policy epochs relevant to the session. It then computes the validation cookie
\begin{align*}
cookie_i = HMAC_{K_D}\big(&ID_i \parallel src_i \parallel X_i \parallel Y \parallel n_i \parallel n_S \parallel a_i \\
&\parallel H(\widetilde{ticket}_i) \parallel H(policy_i) \parallel t_b\big),
\end{align*}
where \(K_D\) is the server cookie key, \(src_i\) is the transport-source binding, and \(t_b\) is a coarse time interval. The server retains only minimal pending-session state until \(m_3\) arrives or a short timeout expires.

For \(\mathsf{Full}\) and \(\mathsf{Recovery}\), the server also authenticates its challenge early by computing
\begin{align*}
\sigma_S^{hello}
=
\mathrm{Sign}_{sk_S}\!\Big(
H(&\texttt{``srvhello''} \parallel H(m_1) \parallel Y \parallel n_S \parallel a_i \\
&\parallel cookie_i \parallel H(policy_i))
\Big),
\end{align*}
and sends \(m_2=(a_i,\ Y,\ n_S,\ cookie_i,\ policy_i,\ \mathrm{aux}_S(a_i)),\) where
\[
\mathrm{aux}_S(a_i)=
\begin{cases}
\varnothing, & a_i=\mathsf{Resume},\\[1mm]
(Cert_S,\sigma_S^{hello}), & a_i\in\{\mathsf{Full},\mathsf{Recovery}\}.
\end{cases}
\]

\paragraph{Message \(m_3\) (ClientAuth):}
After receiving \(m_2\), \(SGN_i\) validates \(Y\) and computes the fresh ECDHE shared secret \( Z_i=x_iY=x_i(yG).\)
If \(a_i\in\{\mathsf{Full},\mathsf{Recovery}\}\), it verifies \(Cert_S\) and \(\sigma_S^{hello}\) before proceeding. Let \(th_{i,1}=H(m_1\parallel m_2)\) denote the first hash of the transcript. The SGN then forms the mode-specific authentication payload
\[
\mathrm{auth}_i(a_i)=
\begin{cases}
(ticket_i,binder_i), & a_i=\mathsf{Resume},\\[1mm]
(Cert_i^{id},\sigma_i^{id}), & a_i=\mathsf{Full},\\[1mm]
(Cert_i^{id},Cert_i^{rec},\mu_i,\sigma_i^{rec}), & a_i=\mathsf{Recovery},
\end{cases}
\]
where \(ticket_i=\widetilde{ticket}_i\) in \(\mathsf{Resume}\) mode.

The handshake secret is derived as
\begin{align*}
hs_i &= HKDF\text{-}Extract(salt_i,\mathsf{enc}(Z_i)),\\
salt_i &=
\begin{cases}
psk_i, & a_i=\mathsf{Resume},\\[1mm]
0^\kappa, & a_i\in\{\mathsf{Full},\mathsf{Recovery}\},
\end{cases}
\end{align*}
where \(psk_i\) is the PSK resumption associated with \(ticket_i\), \(\mathsf{enc}(Z_i)\) is the canonical byte encoding of the ECDHE shared point, and \(0^\kappa\) is the length salt of HKDF, all-zero \(\kappa\). The SGN next computes explicit client side key confirmation
\begin{align*}
k_i^{cfin} &= HKDF\text{-}Expand(hs_i,\texttt{``cfin''},th_{i,2}),\\
Finished_C &= HMAC_{k_i^{cfin}}(th_{i,2}),
\end{align*}
where \(th_{i,2}=H(m_1\parallel m_2\parallel \mathrm{auth}_i(a_i)).\) It then sends \(m_3=(cookie_i,\ \mathrm{auth}_i(a_i),\ Finished_C).\)

\paragraph{Message \(m_4\) (ServerFinish)}
Upon receiving \(m_3\), the server first validates \(cookie_i\). Then it verifies \(\mathrm{auth}_i(a_i)\) according to the selected mode, computes \(Z_i=yX_i\), derives \(hs_i\), and checks \(Finished_C\). If these checks are successful, the server may issue a fresh resumption credential. It first derives the resumption master value \( rms_i = HKDF\text{-}Expand(hs_i,\texttt{``rms''},th_{i,2}).\)

If a new ticket is issued, the server samples a fresh ticket nonce \(\nu_i\), derives \( psk_i^{new} = HKDF\text{-}Expand(rms_i,\texttt{``rpsk''},\nu_i), \) and constructs
\begin{align*}
ticket_i^{new} = AEAD_{K_T}\big(&ID_i \parallel \nu_i \parallel psk_i^{new} \parallel exp_i \\
&\parallel scope_i \parallel e_i^{pol} \parallel e_i^{fw}\big),
\end{align*}
where \(K_T\) is the ticket-protection key, \(exp_i\) is the expiration time, \(scope_i\in\{\texttt{normal},\texttt{restricted}\}\) is the ticket scope, and \((e_i^{pol},e_i^{fw})\) are the bound policy and firmware epochs. The server then sets
\[
\Gamma_i=(ticket_i^{new},\nu_i,scope_i,exp_i)
\qquad \text{or} \qquad
\Gamma_i=\bot.
\]

Let \(th_{i,3}=H(m_1\parallel m_2\parallel m_3\parallel \Gamma_i).\) The server derives the directional traffic keys and the server-finished key as
\begin{align*}
k_i^{capp} &= HKDF\text{-}Expand(hs_i,\texttt{``capp''},th_{i,3}),\\
k_i^{sapp} &= HKDF\text{-}Expand(hs_i,\texttt{``sapp''},th_{i,3}),\\
k_i^{sfin} &= HKDF\text{-}Expand(hs_i,\texttt{``sfin''},th_{i,3}),
\end{align*}
and computes \(Finished_S = HMAC_{k_i^{sfin}}(th_{i,3}).\) Finally, it returns \(m_4=(\Gamma_i,\ Finished_S).\)

Upon receiving \(m_4\), \(SGN_i\) verifies \(Finished_S\) and, if valid, installs \(k_i^{capp}\) and \(k_i^{sapp}\) as the client-to-server and server-to-client traffic keys, respectively. If \(\Gamma_i\neq\bot\), the SGN derives the same \(rms_i\), computes \(psk_i^{new} = HKDF\text{-}Expand(rms_i,\texttt{``rpsk''},\nu_i),\) and stores \((ticket_i^{new},psk_i^{new})\) locally for future resumption. Both parties erase the ephemeral scalars \(x_i\) and \(y\) after successful completion. In \(\mathsf{Resume}\) mode, the successful verification of \(Finished_S\) also authenticates the server under the PSK--ECDHE-derived secret.

The mode-specific behavior of the protocol is summarized in Table~\ref{tab:mode_summary}. Since all accepted modes share the common four-message handshake in Fig.~\ref{fig:common_handshake}, the table highlights only the conditions, authentication payloads, verification requirements, and ticket results that differ between modes.

%-----------------------------------------------------------------------------------------------%
\begin{table*}[t]
%\small
\centering
\caption{Mode-specific operations in the proposed CATA framework.}
\vspace{-1mm}
\label{tab:mode_summary}
\setlength{\tabcolsep}{4pt}
\renewcommand{\arraystretch}{1.16}
\begin{tabular}{@{}l p{0.22\textwidth} p{0.22\textwidth} p{0.25\textwidth} p{0.14\textwidth}@{}}
\toprule
\rowcolor{black!20}
\textbf{Mode} & \textbf{Selection condition} & \textbf{Client authentication payload} & \textbf{Main server checks} & \textbf{Ticket outcome} \\
\midrule

\cellcolor{black!10}\(\mathsf{Resume}\) &
\(T_{i,t}\ge \tau_F+\delta\) and valid \texttt{normal} ticket available &
\(\mathrm{auth}_i(\mathsf{Resume})=(ticket_i,binder_i)\), where
\(binder_i=HMAC_{k_i^{bind}}(th_{i,1})\) and
\(k_i^{bind}=HKDF\text{-}Expand(psk_i,\texttt{``binder''},\epsilon)\) &
Decrypt \(ticket_i\), recover \(psk_i\), verify \(ID_i\), \(exp_i\), \(scope_i=\texttt{normal}\), and check \(binder_i\) &
May issue new \texttt{normal} ticket \\

\addlinespace[1mm]
\cellcolor{black!10}\(\mathsf{Full}\) &
Default path for nodes not eligible for \(\mathsf{Resume}\) and not escalated to \(\mathsf{Recovery}\) &
\(\mathrm{auth}_i(\mathsf{Full})=(Cert_i^{id},\sigma_i^{id})\), where
\(\sigma_i^{id}=\mathrm{Sign}_{sk_i^{id}}(H(\texttt{``Full''}\parallel th_{i,1}))\) &
Validate \(Cert_i^{id}\), verify \(\sigma_i^{id}\), derive \(hs_i=HKDF\text{-}Extract(0^\kappa,\mathsf{enc}(Z_i))\), and verify \(Finished_C\) &
May issue new \texttt{normal} ticket \\

\addlinespace[1mm]
\cellcolor{black!10}\(\mathsf{Recovery}\) &
Trust degraded or hard suspicion flag raised, with a valid Recovery credential available &
\(\mathrm{auth}_i(\mathsf{Recovery})=(Cert_i^{id},Cert_i^{rec},\mu_i,\sigma_i^{rec})\), where
\(\sigma_i^{rec}=\mathrm{Sign}_{sk_i^{rec}}(H(\texttt{``Recovery''}\parallel th_{i,1}\parallel \mu_i))\) &
Validate \(Cert_i^{id}\) and \(Cert_i^{rec}\), ensure both bind to the same \(ID_i\), verify freshness and revocation status of the Recovery credential, check \(\mu_i\), verify \(\sigma_i^{rec}\) and \(Finished_C\) &
No ticket or short-lived \texttt{restricted} ticket \\

\addlinespace[1mm]
\cellcolor{black!10}\(\mathsf{Quarantine}\) &
\(\chi^{\mathrm{rev}}=1\), or low trust, or suspicious node without valid Recovery credential &
No accepted client-authentication path; server returns
\(m_2^{\mathrm{deny}}=(\mathsf{Quarantine},reason_i,retry_i,rem_i)\) &
No key derivation; no later protocol messages processed &
No ticket issued \\

\bottomrule
\end{tabular}
\vspace{-4mm}
\end{table*}

%%%%%%%%%%%%%%%%%%%%%%%%%%%%%%%%%%%%%%%%%%%%%%%%%%%%%%%%%%%%%%%%%%%%%%%%%%%%%%%%%%%%%%
%%%%%%%%%%%%%%%%%%%%%%%%%%%%%%%%%%%%%%%%%%%%%%%%%%%%%%%%%%%%%%%%%%%%%%%%%%%%%%%%%%%%%%
\vspace{-3mm}
\section{Security Analysis}\label{sec:analysis}
\vspace{-1mm}

This section presents a game-based security analysis of the proposed CATA framework for the accepting modes \(\mathsf{Resume}\), \(\mathsf{Full}\), and \(\mathsf{Recovery}\). The mode \(\mathsf{Quarantine}\) is excluded because it does not yield an accepted session key. Our goals are mutual authentication, AKE security, forward secrecy, and transcript/mode binding for fresh sessions. Table~\ref{tab:assumptions} summarizes the assumptions used throughout the analysis. A key mode-specific guarantee is that a server side \(\mathsf{Recovery}\) session remains secure against compromise of the standard long-term identity credential as long as the independent recovery credential is not exposed.

\begin{table}[t]
%\small
\centering
\caption{Assumptions used in the security analysis.}
\vspace{-1mm}
\label{tab:assumptions}
\setlength{\tabcolsep}{4pt}
\renewcommand{\arraystretch}{1.14}
\begin{tabular}{@{}p{0.12\columnwidth}p{0.80\columnwidth}@{}}
\toprule
\rowcolor{black!20}
\textbf{ID} & \textbf{Assumption} \\
\midrule
\textbf{A1}& The signature scheme \(\Sigma\) used for server, identity, and Recovery authentication is EUF-CMA secure. If Recovery is realized through TPM/TEE quotes, the corresponding quote mechanism is assumed unforgeable in the same sense. \\[1mm]

\textbf{A2} & The elliptic-curve group \(\mathbb{G}=\langle G\rangle\) used for ECDHE satisfies the DDH assumption. \\[1mm]

\textbf{A3} & The transcript hash \(H\) is collision resistant. \\[1mm]

\textbf{A4} & HKDF and HMAC behave as PRFs when keyed by secret material derived from the relevant authentication secret and/or the ECDHE shared point. \\[1mm]

\textbf{A5} & The ticket construction \(ticket_i = AEAD_{K_T}(\cdot)\) provides IND-CCA confidentiality and INT-CTXT integrity, so an adversary cannot recover \(psk_i\) from an uncorrupted ticket or modify bound fields without detection. \\
\bottomrule
\end{tabular}
\vspace{-4mm}
\end{table}

%--------------------------------------------------------------------------------------------------%

\subsection{AKE Model}\label{sec:ake-model}

Building on the threat model in Section~\ref{sec:threat-model}, we model CATA-KEY using a multi-session AKE experiment with a probabilistic polynomial-time active adversary $\mathcal{A}$ that controls the network. Each entity $U\in\{S,SGN_1,\ldots,SGN_N\}$ may execute multiple sessions $\Pi_U^s$. The adversary may issue $\mathsf{Send}(\Pi_U^s,m)$, $\mathsf{CorruptID}(SGN_i)$, $\mathsf{CorruptREC}(SGN_i)$, $\mathsf{Reveal}(\Pi_U^s)$, and $\mathsf{Test}(\Pi_U^s)$ queries. These queries expose, respectively, the identity/software state, including stored tickets and PSKs, and the recovery authentication capability defined in Section~\ref{sec:threat-model}. The $\mathsf{Reveal}$ query returns an accepted session key, whereas a single $\mathsf{Test}$ query to a fresh accepted session returns its real key when $b=1$ or an independent random key when $b=0$. Server secrets remain unexposed as assumed in Section~\ref{sec:threat-model}.

For an accepted session $\Pi_U^s$, define $\mathsf{sid}(\Pi_U^s)=H(m_1\parallel m_2\parallel m_3\parallel m_4)$, and let $\mathsf{pid}(\Pi_U^s)$ be the validated peer identity obtained from the certificate or ticket state. Two accepted sessions are partners if they have the same $\mathsf{sid}$ and reciprocal peer identities. Let $\mathsf{mode}(\Pi_U^s)\in \ \mathsf{resume},\mathsf{full},\mathsf{recovery}\}$ and define the corresponding client-authentication secret as
\[
\alpha_i(a)=
\begin{cases}
psk_i,      & a=\mathsf{resume},\\
sk_i^{id},  & a=\mathsf{full},\\
sk_i^{rec}, & a=\mathsf{recovery}.
\end{cases}
\]

An accepted server session $\Pi_S^s$ naming $SGN_i$ is \emph{fresh} if neither it nor its partner, if any, has been queried to $\mathsf{Reveal}$, and $\alpha_i(\mathsf{mode}(\Pi_S^s))$ was not exposed before acceptance. Thus, exposing $sk_i^{id}$ alone does not compromise the freshness of a Recovery session while $sk_i^{rec}$ remains protected. Client side freshness is analogous and additionally excludes exposure of the client's live local state before acceptance. After its $\mathsf{Test}$ query, $\mathcal{A}$ outputs a bit $b'$, and its AKE advantage is
\[
\mathrm{Adv}^{\mathrm{ake}}_{\Pi}(\mathcal{A})
=
\left|\Pr[b'=b]-\frac{1}{2}\right|.
\]

%-----------------------------------------------------------------------------------------------%
\vspace{-4mm}
\subsection{Security Guarantees}\label{sec:security-guarantees}
\vspace{-1mm}

\noindent\textbf{Theorem 1.}
Let \(\Pi\) denote the proposed trust-adaptive protocol restricted to the accepting modes
\(\mathsf{resume}\), \(\mathsf{full}\), and \(\mathsf{recovery}\).
For any probabilistic polynomial-time (PPT) adversary \(\mathcal{A}\) making at most \(q_s\) session activations,
\begin{equation}
\mathrm{Adv}^{\mathrm{ake}}_{\Pi}(\mathcal{A})
\le
\sum_{a\in\{\mathsf{resume},\mathsf{full},\mathsf{recovery}\}}
\Pr[\mathsf{mode}_{\mathrm{test}}=a]\;\epsilon_a ,
\label{eq:main-theorem-bound}
\end{equation}
where
\begin{align*}
\epsilon_{\mathsf{resume}}
&=
\mathrm{poly}(q_s)\big(
\Delta_{\mathrm{ddh}}+\Delta_{\mathrm{prf}}+\Delta_{\mathrm{ticket}}+\Delta_H
\big), \\
\epsilon_{\mathsf{full}}
&=
\mathrm{poly}(q_s)\big(
\Delta_{\mathrm{ddh}}+\Delta_{\mathrm{prf}}+\Delta_{\mathrm{sig},S}+\Delta_{\mathrm{sig},id}+\Delta_H
\big), \\
\epsilon_{\mathsf{recovery}}
&=
\mathrm{poly}(q_s)\big(
\Delta_{\mathrm{ddh}}+\Delta_{\mathrm{prf}}+\Delta_{\mathrm{sig},S}+\Delta_{\mathrm{sig},rec}+\Delta_H
\big).
\end{align*}
Here,
\begin{align*}
\Delta_{\mathrm{ddh}} =
\mathrm{Adv}^{\mathrm{ddh}}_{\mathbb{G}}(\mathcal{B}_{ddh}), \quad
\Delta_{\mathrm{prf}} =
\mathrm{Adv}^{\mathrm{prf}}_{\mathrm{HKDF/HMAC}}(\mathcal{B}_{prf}), \\
\Delta_{\mathrm{sig},S} =
\mathrm{Adv}^{\mathrm{euf}}_{\Sigma}(\mathcal{B}_{S}), \quad
\Delta_{\mathrm{sig},id} =
\mathrm{Adv}^{\mathrm{euf}}_{\Sigma}(\mathcal{B}_{id}), \\
\Delta_{\mathrm{sig},rec} =
\mathrm{Adv}^{\mathrm{euf}}_{\Sigma}(\mathcal{B}_{rec}), \quad
\Delta_H =
\mathrm{Adv}^{\mathrm{cr}}_{H}(\mathcal{B}_{H}), \\
\Delta_{\mathrm{ticket}} =
\mathrm{Adv}^{\mathrm{ind\text{-}cca}}_{\mathrm{AEAD}_T}(\mathcal{B}_{T,c})
+
\mathrm{Adv}^{\mathrm{int\text{-}ctxt}}_{\mathrm{AEAD}_T}(\mathcal{B}_{T,i}).
\end{align*}
Therefore, for fresh accepted sessions, the protocol achieves explicit mutual authentication, AKE security, and forward secrecy.

\medskip
\noindent\textbf{Theorem 2.}
Let \(\Pi_S^s\) be an honest accepted server side \(\mathsf{Recovery}\)-mode session naming \(SGN_i\). Suppose \(\mathsf{CorruptID}(SGN_i)\) may occur before acceptance, but \(\mathsf{CorruptREC}(SGN_i)\) does not. Then any PPT adversary \(\mathcal{A}\) that causes \(\Pi_S^s\) to accept without an honest matching Recovery session yields either (i) a forgery under \(sk_i^{rec}\), (ii) a forgery under \(sk_S\), or (iii) a collision in \(H\). Consequently, compromise of the standard long-term identity key \(sk_i^{id}\) alone does not enable server side impersonation in \(\mathsf{Recovery}\) mode.

\begin{table}[t]
%\small
\centering
\caption{Summary of formal guarantees.}
\label{tab:security_summary}
\setlength{\tabcolsep}{4pt}
\renewcommand{\arraystretch}{1.14}
\begin{tabular}{@{}p{0.16\columnwidth}p{0.30\columnwidth}p{0.44\columnwidth}@{}}
\toprule
\rowcolor{black!20}
\textbf{Result} & \textbf{Setting} & \textbf{Guarantee} \\
\midrule
Theorem 1 &
Fresh accepted sessions in \(\mathsf{resume}\), \(\mathsf{full}\), and \(\mathsf{recovery}\) &
Explicit mutual authentication, AKE security, and forward secrecy under DDH, PRF, EUF-CMA, collision resistance, and AEAD security assumptions. \\[1mm]

Theorem 2 &
Server side \(\mathsf{Recovery}\) session with \(\mathsf{CorruptID}(SGN_i)\) allowed but \(\mathsf{CorruptREC}(SGN_i)\) disallowed &
Compromise of the standard long-term identity key alone does not enable server side impersonation in \(\mathsf{Recovery}\) mode. \\[1mm]

Derived properties &
All accepted modes after server action selection &
Replay resistance, mode and downgrade resistance, ticket-scope enforcement, MitM resistance, transcript-splicing resistance, and unknown-key-share resistance. \\
\bottomrule
\end{tabular}
\vspace{-4mm}
\end{table}

Table~\ref{tab:security_summary} summarizes the main guarantees established by Theorems~1 and~2 together with the derived properties implied by the authenticated transcript and the ticket construction. In particular, replay resistance follows because each accepting mode binds fresh transcript material to the client-authentication value, while the same transcript binding also yields mode and downgrade resistance. Ticket-scope enforcement follows because the scope, expiration, identity, and epoch values are protected inside \(ticket_i=AEAD_{K_T}(\cdot)\), and the newly issued ticket metadata \(\Gamma_i\) are bound into the finished \textsf{Finished} transcript from the server. MitM, transcript-splicing, and unknown-key-share resistance follow because the identities of the peers are validated from the certificates or the state of the ticket, and the resulting session key is bound to \(th_{i,3}\).

The primary low-overhead protection mechanism used before computationally expensive verification operations is stateless cookies, as follows:
\[
\begin{aligned}
cookie_i
&=
HMAC_{K_D}\big(
ID_i \parallel src_i \parallel X_i \parallel Y \parallel n_i \parallel n_S \\
&\qquad\parallel a_i \parallel H(\widetilde{ticket}_i)\parallel H(policy_i)\parallel t_b
\big).
\end{aligned}
\]
If HMAC is a secure pseudorandom function (PRF) under \(K_D\), then for any PPT adversary \(\mathcal{A}\) making at most \(q\) queries, the probability of producing a valid cookie for a fresh tuple without prior server issuance is at most \( \mathrm{Adv}^{\mathrm{prf}}_{\mathrm{HMAC}}(\mathcal{A})+\mathrm{negl}(\lambda), \)
where \(\lambda\) is the HMAC output length. Hence, except with negligible probability, an adversary cannot force the server to perform expensive certificate or recovery-credential verification on an unauthenticated tuple. More generally, because trust is computed from server-observable evidence and administrative state, an SGN cannot directly set its own trust score \(T_{i,t}\) or force the server to execute \(\mathsf{resume}\) when \(g(T_{i,t},\chi_{i,t})\) selects \(\mathsf{full}\), \(\mathsf{recovery}\) or \(\mathsf{quarantine}\).

%%%%%%%%%%%%%%%%%%%%%%%%%%%%%%%%%%%%%%%%%%%%%%%%%%%%%%%%%%%%%%%%%%%%%%%%%%%%%%%%%%%%%%%%%%%%%%%%%%%%%
\vspace{-3mm}
\section{Results}\label{sec:results}
\vspace{-1mm}

This section evaluates the CATA framework in a live desktop–Raspberry Pi deployment, measuring local processing cost, communication overhead, and behavior in the \(\mathsf{Resume}\), \(\mathsf{Full}\), and \(\mathsf{Recovery}\) modes. \(\mathsf{Quarantine}\) is excluded from key-establishment cost analysis because it does not produce an accepted session key, but its denial latency and message overhead are reported. For payload sizes, public P-256 keys use compressed SEC1 encoding (33 bytes). Session tickets are 64-byte tokens in \(\mathsf{Resume}\) and 48-byte restricted tickets in \(\mathsf{Recovery}\). The platform claim \(\mu_i\) is a 48-byte signed claim.

The server runs on a desktop with Ubuntu 22.04.5 LTS (64-bit), an Intel Core i9-14900 CPU, 32 GB RAM, and an NVIDIA GeForce RTX 4080 SUPER GPU. Client side (SGN) measurements use a Raspberry Pi 5 with a 2.4 GHz quad-core 64-bit ARM Cortex-A76 CPU with cryptographic extensions and 8 GB LPDDR4X-4267 SDRAM over wired Ethernet. During prototyping, handshake messages \(m_1\)–\(m_4\) are sent over HTTP. Reported byte counts exclude HTTP headers, transport-layer framing, and link-layer headers, and thus reflect only protocol payload size.

%-----------------------------------------------------------------------------------------%
\vspace{-3mm}
\subsection{Per-Mode Cost}\label{sec:per_node}

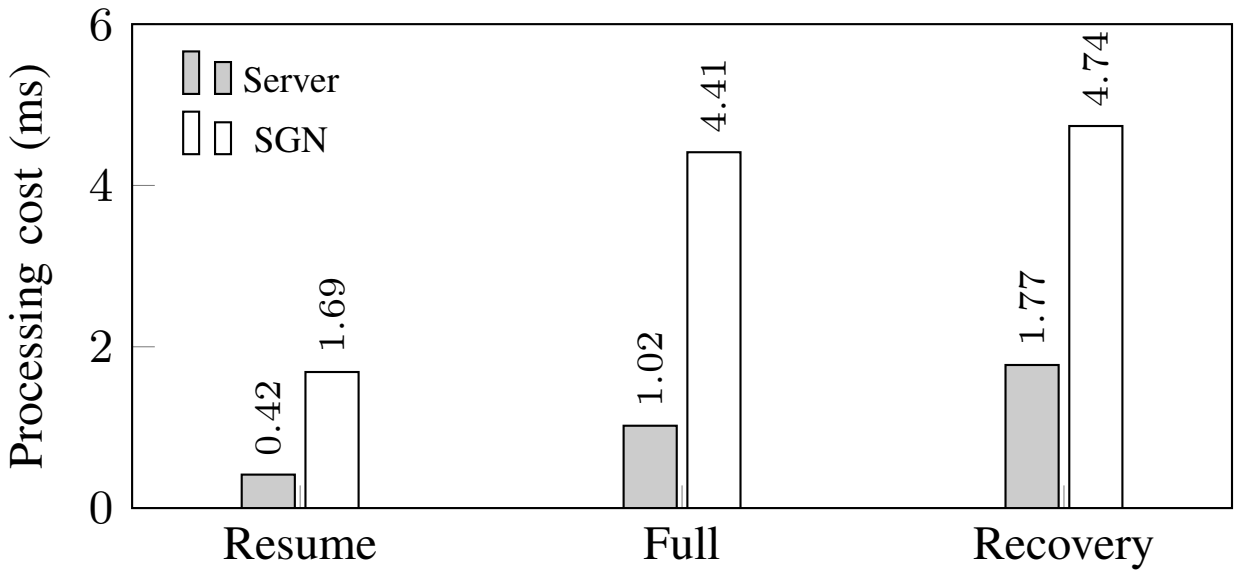
\begin{figure}[t]
\centering

% ---------------- Panel (a) ----------------
\begin{subfigure}[t]{\columnwidth}
\centering
\begin{tikzpicture}
\begin{axis}[
    ybar,
    bar width=10pt,
    width=\columnwidth,
    height=0.54\columnwidth,
    ymin=0,
    ymax=6.0,
    ylabel={Processing cost (ms)},
    symbolic x coords={Resume,Full,Recovery},
    xtick=data,
    enlarge x limits=0.22,
    legend style={
        font=\scriptsize,
        at={(0.03,0.97)},
        anchor=north west,
        draw=none
    },
    tick label style={font=\small},
    label style={font=\small},
    nodes near coords,
    every node near coord/.append style={font=\scriptsize, rotate=90, anchor=west},
    tick align=inside,
    tick pos=left
]
\addplot[
    draw=black,
    fill=black!20
] coordinates {
    (Resume,0.415) (Full,1.021) (Recovery,1.774)
};
\addlegendentry{Server}

\addplot[
    draw=black,
    pattern=north east lines,
    pattern color=black,
    fill=white
] coordinates {
    (Resume,1.687) (Full,4.412) (Recovery,4.737)
};
\addlegendentry{SGN}
\end{axis}
\end{tikzpicture}
\vspace{-3mm}
\caption{Measured local processing cost per accepted session.}
\label{fig:comp_redesign_a}
\end{subfigure}

\vspace{1mm}

% ---------------- Panel (b) ----------------
\begin{subfigure}[t]{\columnwidth}
\centering
\begin{tikzpicture}
\begin{axis}[
    ybar,
    bar width=11pt,
    width=\columnwidth,
    height=0.50\columnwidth,
    ymin=0,
    ymax=15,
    ylabel={Total local cost (ms)},
    symbolic x coords={Resume,Full,Recovery,TLS13,Hafeez,Zafar},
    xtick=data,
    xticklabels={Resume,Full,Recovery,TLS1.3,\cite{hafeez2025secure},\cite{zafar2025lseg}},
    enlarge x limits=0.10,
    tick label style={font=\small},
    label style={font=\small},
    %x tick label style={rotate=35,anchor=east},
    nodes near coords,
    every node near coord/.append style={font=\scriptsize, rotate=90, anchor=west},
    tick align=inside,
    tick pos=left
]
\addplot[
    draw=black,
    fill=black!10
] coordinates {
    (Resume,2.12)
    (Full,5.433)
    (Recovery,6.511)
    (TLS13,9.56)
    (Hafeez,9.19)
    (Zafar,3.68)
};
\end{axis}
\end{tikzpicture}
\vspace{-3mm}
\caption{Processing cost comparison with representative baseline protocols.}
\label{fig:comp_redesign_b}
\end{subfigure}

\vspace{-2mm}
\caption{Local processing cost of the proposed CATA framework and comparison with representative baseline schemes.
%including TLS~1.3, Hafeez et al.~\cite{hafeez2025secure}, and Zafar et al.~\cite{zafar2025lseg}.
}
\label{fig:comp_redesign}
\vspace{-3mm}
\end{figure}

Fig.~\ref{fig:comp_redesign} reports the measured local processing cost per accepted session for the three accepting modes. The computational cost is defined as the \emph{local active processing time} at each endpoint, excluding network waiting time. On the server side, this cost is obtained by summing the measured phases for handling \(m_1\), sending \(m_2\), handling \(m_3\), and sending \(m_4\). On the SGN side, it is obtained by summing the corresponding phases for building and sending \(m_1\), receiving and processing \(m_2\), sending \(m_3\), and processing \(m_4\). This separation is important because server-SGN deployment introduces non-negligible transport and scheduling delay.

Fig.~\ref{fig:comp_redesign}(a) shows that \(\mathsf{Resume}\) is clearly the cheapest accepted mode: it reduces local processing on the SGN-side by approximately \(61.5\%\) relative to \(\mathsf{Full}\) and by \(64.2\%\) relative to \(\mathsf{Recovery}\). On the server side, the reduction is approximately \(59.4\%\) relative to \(\mathsf{Full}\). This is the principal system benefit of the trust-adaptive design: high-trust nodes can be served through a low-cost path without repeatedly incurring the certificate-based overhead of \(\mathsf{Full}\) mode.

Second, \(\mathsf{Recovery}\) is more expensive than \(\mathsf{Full}\), with most of the increase appearing on the server, where the additional Recovery-certificate and platform-claim verification are performed. In measurements, \(\mathsf{Recovery}\) adds approximately \(73.8\%\) server side local processing and \(7.4\%\) SGN-side local processing relative to \(\mathsf{Full}\). This overhead is acceptable because \(\mathsf{Recovery}\) is invoked only for suspicious nodes and provides a genuinely stronger admission condition relying on an independent Recovery credential rather than another proof of the same standard identity key.

Figure \ref{fig:comp_redesign}(b) shows the CATA framework compared to both standard and recent protocols. All protocols ran on the same testbed, combining server and SGN time to ensure a fair comparison. The \(\mathsf{Resume}\) mode takes only \(2.12\) ms, reducing costs by \(77.8\%\) compared to TLS~1.3, \(76.9\%\) compared to Hafeez et al.~\cite{hafeez2025secure}, and \(42.4\%\) compared to Zafar et al.~\cite{zafar2025lseg}, even though Zafar et al. \cite{zafar2025lseg} offers a lightweight key establishment protocol. Additionally, the stronger \(\mathsf{Full}\) and \(\mathsf{Recovery}\) modes also show cost savings compared to TLS~1.3 and Hafeez et al. \cite{hafeez2025secure}. This highlights the importance of using a dynamic framework rather than a static one.

%----------------------------------------------------------------------------------------%
\vspace{-3mm}
\subsection{Communication Overhead}

\begin{table}[t]
\small
\centering
\caption{Measured handshake payload size by mode.}
\vspace{-2mm}
\label{tab:comm_redesign}
\begin{tabular}{@{}lccccc@{}}
\toprule
\textbf{Mode} & \(\mathbf{m_1}\) \textbf{(B)} & \(\mathbf{m_2}\) \textbf{(B)} & \(\mathbf{m_3}\) \textbf{(B)} & \(\mathbf{m_4}\) \textbf{(B)} & \textbf{Total} \\
\midrule
\(\mathsf{Resume}\)     & 180 & 115 & 203 & 164 & \(662\) B \\
\(\mathsf{Full}\)       &  80 & 305 & 258 & 164 & \(807\) B \\
\(\mathsf{Recovery}\)   &  80 & 304 & 407 & 164 & \(955\) B \\
\(\mathsf{Quarantine}\) &  80 &  70 &   0 &   0 & \(150\) B \\
\bottomrule
\end{tabular}
\vspace{-4mm}
\end{table}

Table~\ref{tab:comm_redesign} reports the measured handshake payload size by mode in the prototype implementation. These values correspond to the serialized protocol messages exchanged in the desktop--Raspberry Pi deployment.

The results show that \(\mathsf{Resume}\) is the most communication-efficient accepted mode once a ticket has been provisioned, although \(m_1\) becomes larger because it carries the candidate ticket. The highest communication overhead occurs in \(\mathsf{Recovery}\), where \(SGN_i\) transmits both the ordinary identity certificate and the recovery credential together with the platform claim. Compared to the mode \(\mathsf{Full}\), the total communication overhead of \(\mathsf{Recovery}\) increases from \(807\)~B to \(955\)~B, i.e., approximately \(18.3\%\). In contrast, \(\mathsf{Quarantine}\) remains very lightweight because the exchange terminates after \(m_2\), and no subsequent key establishing messages are transmitted.

%-----------------------------------------------------------------------------------%
%-----------------------------------------------------------------------------------%
\vspace{-3mm}
\subsection{Deployment-Level Benefit}

\begin{table*}[t]
\footnotesize
\centering
\caption{Average per-session cost and payload under different operating mixes and static baselines.}
\vspace{-1mm}
\label{tab:workload_mix}
\begin{tabular}{@{}lcccccc@{}}
\toprule
\textbf{Operating modes} &
\shortstack{\textbf{Mode mix (\%)}\\\textbf{(R/F/Rec/Q)}} &
\shortstack{\textbf{Accepted}\\\textbf{sessions (\%)}} &
\shortstack{\textbf{Avg. server}\\\textbf{cost (ms)}} &
\shortstack{\textbf{Avg. SGN}\\\textbf{cost (ms)}} &
\shortstack{\textbf{Avg.}\\\textbf{payload (B)}} &
\shortstack{\textbf{SGN saving}\\\textbf{vs.\ always-full}} \\
\midrule
Always-full baseline     & 0/100/0/0   & 100 & 1.021 & 4.412 & 807 & -- \\
Always-recovery baseline & 0/0/100/0   & 100 & 1.774 & 4.737 & 955 & -- \\
Trusted-dominated        & 75/20/4/1   & 99  & 0.592 & 2.368 & 703 & 46.3\% \\
Mixed                    & 45/40/10/5  & 95  & 0.813 & 3.160 & 754 & 28.4\% \\
Stressed                 & 20/45/20/15 & 85  & 1.056 & 3.850 & 808 & 12.7\% \\
\bottomrule
\end{tabular}
\vspace{-5mm}
\end{table*}

The per-mode cost $C$ (Figure~\ref{fig:comp_redesign}(a)) and payload $B$ (Table~V) describe a single session. To estimate the average over a deployment, let \(\alpha_R\), \(\alpha_F\), \(\alpha_{Rec}\), and \(\alpha_Q\) denote the fractions of session attempts sent to \(\mathsf{Resume}\), \(\mathsf{Full}\), \(\mathsf{Recovery}\), and \(\mathsf{Quarantine}\), respectively. For accepted sessions, the average computation cost is \(\bar{C}_{acc} = \frac{\alpha_R C_R + \alpha_F C_F + \alpha_{Rec} C_{Rec}}{\alpha_R+\alpha_F+\alpha_{Rec}}\), and the average payload is \(\bar{B}_{acc} = \frac{\alpha_R B_R + \alpha_F B_F + \alpha_{Rec} B_{Rec}}{\alpha_R+\alpha_F+\alpha_{Rec}}\).

We compare the adaptive framework with two static policies: \emph{always-full}, in which every accepted node uses \(\mathsf{Full}\), and \emph{always-recovery}, in which every accepted node uses \(\mathsf{Recovery}\). Always-recovery is an upper bound, because \(\mathsf{Recovery}\) has the highest cost and payload. Each mix in Table~\ref{tab:workload_mix} gives the percentage of sessions in \(\mathsf{Resume}\), \(\mathsf{Full}\), \(\mathsf{Recovery}\), and \(\mathsf{Quarantine}\) (R/F/Rec/Q). The trusted-dominated mix (75/20/4/1) models normal operation: 75\% of sessions resume, and only 5\% come from suspicious or low-trust nodes (4\% \(\mathsf{Recovery}\) and 1\% \(\mathsf{Quarantine}\)). The mixed (45/40/10/5) and stressed (20/45/20/15) cases raise this value to 15\% and 35\%. For comparison, 8.5\% of the 42,372 customers in the SGCC dataset are labeled as electricity thieves~\cite{zheng2017wide}, which equals 8.5\% of sessions if all nodes connect equally often, so the three mixes cover values below and above this figure. The \(\mathsf{Full}\) percentage also rises, from 20\% to 40\% and 45\%, because more nodes fall to medium trust or lose a valid ticket, for example after a firmware update.

The adaptive design has a lower average cost than always-full exactly when $\alpha_R (C_F - C_R) > \alpha_{Rec} (C_{Rec} - C_F)$. This condition does not depend on $\alpha_F$, because \(\mathsf{Full}\) sessions cost the same under both policies. With the measured values, it becomes $\alpha_R > 0.12\,\alpha_{Rec}$ for the SGN, $\alpha_R > 1.24\,\alpha_{Rec}$ for the server, and $\alpha_R > 1.02\,\alpha_{Rec}$ for the payload. The trusted-dominated and mixed cases meet all three conditions. In the trusted-dominated mix, the average SGN cost falls from 4.412~ms to 2.368~ms (46.3\%), and the average server cost falls from 1.021~ms to 0.592~ms. The stressed mix ($\alpha_R = \alpha_{Rec} = 20\%$) meets only the SGN condition: its SGN cost is 12.7\% lower than always-full, but its server cost (1.056~ms versus 1.021~ms) and payload (808~B versus 807~B) are higher.

%-----------------------------------------------------------------------------------%
\vspace{-4mm}
\subsection{Operational Scenarios}
\vspace{-1mm}

Table~\ref{tab:scenario_eval} presents the measured operational scenarios, including an empirical assessment of compromise involving only the standard long-term identity credential. The latency values represent the end-to-end handshake completion times as observed by the SGN.

\begin{table*}[t]
\small
\centering
\caption{Measured operational scenarios in the Server-SGN deployment.}
\vspace{-1mm}
\label{tab:scenario_eval}
\begin{tabular}{@{}l p{0.31\textwidth} c c p{0.24\textwidth} c@{}}
\toprule
\textbf{Case} & \textbf{Observed evidence} & \(\boldsymbol{T_{i,t}}\) & \textbf{Mode} & \textbf{Outcome} & \textbf{Latency (ms)} \\
\midrule
A & High trust, no stored ticket at session start, valid credentials & 88 & \(\mathsf{Full}\) & Accepted; normal ticket issued & 47.336 \\
B & High trust with a valid stored ticket after a prior successful session & 88 & \(\mathsf{Resume}\) & Accepted; normal ticket retained/rotated & 45.839 \\
C & Suspicious node with a valid Recovery credential and platform claim & 55 & \(\mathsf{Recovery}\) & Accepted; restricted ticket issued & 47.704 \\
D & Recovery required, but recovery authentication is invalid (empirical proxy for identity-credential-only compromise) & 55 & \(\mathsf{Recovery}\) & Rejected during Recovery-mode authentication & 47.216 \\
E & Low trust at admission decision & 35 & \(\mathsf{Quarantine}\) & Denied in \(m_2^{\mathrm{deny}}\); no further handshake messages are exchanged & 2.346 \\
\bottomrule
\end{tabular}
\vspace{-5mm}
\end{table*}

\begin{comment}
    \begin{figure}[t]
\centering
\begin{tikzpicture}
\begin{axis}[
    ybar,
    bar width=10pt,
    width=\columnwidth,
    height=0.60\columnwidth,
    ymin=0,
    ymax=65,
    ylabel={Handshake latency (ms)},
    symbolic x coords={Resume,Full,Recovery,Quarantine},
    xtick=data,
    legend style={
        font=\scriptsize,
        at={(0.75,0.97)},
        anchor=north west,
        draw=none
    },
    tick label style={font=\small},
    label style={font=\small},
    nodes near coords,
    every node near coord/.append style={font=\scriptsize, rotate=90, anchor=west},
    grid=major,
    grid style={draw=gray!20},
    tick align=inside,
    tick pos=left
]
\addplot[
    draw=black,
    fill=black!20
] coordinates {
    (Resume,42.885)
    (Full,45.205)
    (Recovery,46.259)
    (Quarantine,0.931)
};
\addlegendentry{Server}

\addplot[
    draw=black,
    pattern=north east lines,
    pattern color=black,
    fill=white
] coordinates {
    (Resume,44.128)
    (Full,46.444)
    (Recovery,47.564)
    (Quarantine,2.113)
};
\addlegendentry{SGN}
\end{axis}
\end{tikzpicture}
\vspace{-4mm}
\caption{End-to-end handshake latency.}
\vspace{-5mm}
\label{fig:latency_live}
\end{figure}
\end{comment}

The measured results confirm the intended mode ordering: a node without a stored ticket follows \(\mathsf{Full}\), a previously authenticated high-trust node can use \(\mathsf{Resume}\), a suspicious but recoverable node is escalated to \(\mathsf{Recovery}\), and a low-trust node is denied through \(\mathsf{Quarantine}\). Case~D provides an empirical proxy for the formal guarantee in Theorem~2: once the server selects \(\mathsf{Recovery}\), successful admission depends on the independent recovery credential rather than the standard long-term identity credential alone. By contrast, \(\mathsf{Quarantine}\) fails rapidly because the exchange terminates after the denial response.

\vspace{-4mm}
\subsection{Application Layer Integration}
\vspace{-1mm}
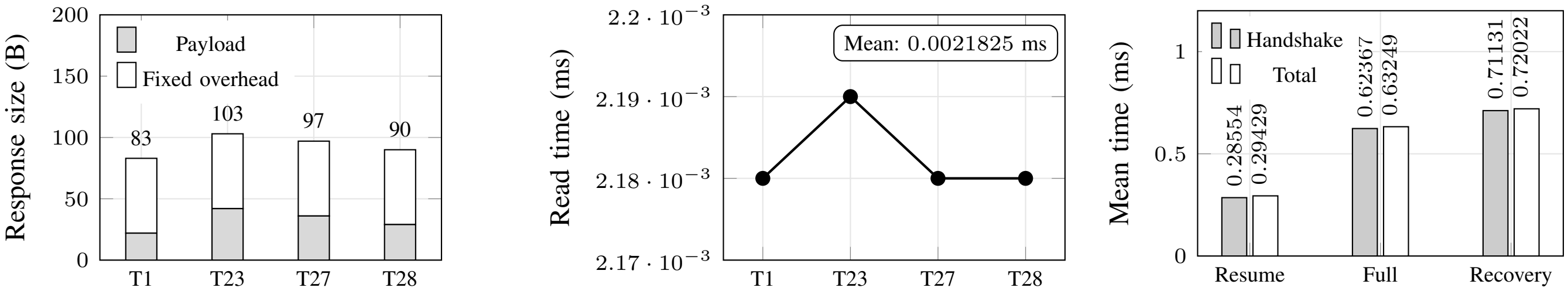
\begin{figure*}[t]
\centering

% ===================== (a) =====================
\begin{subfigure}[t]{0.3\textwidth}
\centering
\begin{tikzpicture}
\begin{axis}[
    ybar stacked,
    bar width=10pt,
    width=\linewidth,
    height=0.8\linewidth,
    ymin=0,
    ymax=200,
    ylabel={Response size (B)},
    symbolic x coords={T1,T23,T27,T28},
    xtick=data,
    xticklabels={T1,T23,T27,T28},
    enlarge x limits=0.16,
    tick label style={font=\scriptsize},
    label style={font=\small},
    legend style={
        font=\scriptsize,
        at={(0.02,0.98)},
        anchor=north west,
        draw=none
    },
    grid=major,
    grid style={draw=gray!20}
]
\addplot[
    draw=black,
    fill=black!15
] coordinates {
    (T1,22)
    (T23,42)
    (T27,36)
    (T28,29)
};
\addlegendentry{Payload}

\addplot[
    draw=black,
    pattern=north east lines,
    pattern color=black,
    fill=white
] coordinates {
    (T1,61)
    (T23,61)
    (T27,61)
    (T28,61)
};
\addlegendentry{Fixed overhead}

\node[font=\scriptsize, anchor=south] at (axis cs:T1,84.5)  {83};
\node[font=\scriptsize, anchor=south] at (axis cs:T23,104.5) {103};
\node[font=\scriptsize, anchor=south] at (axis cs:T27,98.5)  {97};
\node[font=\scriptsize, anchor=south] at (axis cs:T28,91.5)  {90};

\end{axis}
\end{tikzpicture}
\vspace{-3mm}
\caption{Response size.}
\label{fig:c1222_app_a}
\end{subfigure}
\hfill
% ===================== (b) =====================
\begin{subfigure}[t]{0.3\textwidth}
\centering
\begin{tikzpicture}
\begin{axis}[
    width=\linewidth,
    height=0.8\linewidth,
    ymin=0.00217,
    ymax=0.00220,
    ylabel={Read time (ms)},
    symbolic x coords={T1,T23,T27,T28},
    xtick=data,
    xticklabels={T1,T23,T27,T28},
    enlarge x limits=0.15,
    tick label style={font=\scriptsize},
    label style={font=\small},
    grid=major,
    grid style={draw=gray!20},
    scaled y ticks=false
]
\addplot[
    draw=black,
    thick,
    mark=*,
    mark size=2.0pt
] coordinates {
    (T1,0.00218)
    (T23,0.00219)
    (T27,0.00218)
    (T28,0.00218)
};

\node[
    draw=black,
    fill=white,
    rounded corners=1mm,
    font=\scriptsize,
    anchor=north east
] at (rel axis cs:0.98,0.96) {Mean: $0.0021825$ ms};

\end{axis}
\end{tikzpicture}
\vspace{-7mm}
\caption{Per-table protected read time.}
\label{fig:c1222_app_b}
\end{subfigure}
\hfill
% ===================== (c) =====================
\begin{subfigure}[t]{0.3\textwidth}
\centering
\begin{tikzpicture}
\begin{axis}[
    ybar,
    bar width=8pt,
    width=1.05\linewidth,
    height=0.80\linewidth,
    ymin=0,
    ymax=1.2,
    ylabel={Mean time (ms)},
    symbolic x coords={Resume,Full,Recovery},
    xtick=data,
    xticklabels={Resume,Full,Recovery},
    enlarge x limits=0.2,
    tick label style={font=\scriptsize},
    label style={font=\small},
    legend style={
        font=\scriptsize,
        at={(0.01,0.98)},
        anchor=north west,
        draw=none
    },
    grid=major,
    grid style={draw=gray!20},
    tick align=inside,
    tick pos=left,
    scaled y ticks=false
]

% Handshake bar
\addplot[
    draw=black,
    fill=black!20,
    bar shift=-5pt,
    nodes near coords,
    point meta=y,
    every node near coord/.append style={
        font=\scriptsize,
        rotate=90,
        anchor=west
    },
    nodes near coords={\pgfmathprintnumber[fixed,precision=5]{\pgfplotspointmeta}}
] coordinates {
    (Resume,0.28554)
    (Full,0.62367)
    (Recovery,0.71131)
};
\addlegendentry{Handshake}

% Total bar
\addplot[
    draw=black,
    pattern=north east lines,
    pattern color=black,
    fill=white,
    bar shift=5pt,
    nodes near coords,
    point meta=y,
    every node near coord/.append style={
        font=\scriptsize,
        rotate=90,
        anchor=west,
        yshift=2pt
    },
    nodes near coords={\pgfmathprintnumber[fixed,precision=5]{\pgfplotspointmeta}}
] coordinates {
    (Resume,0.29429)
    (Full,0.63249)
    (Recovery,0.72022)
};
\addlegendentry{Total}

\end{axis}
\end{tikzpicture}
\vspace{-3mm}
\caption{Handshake and total execution time.}
\label{fig:c1222_app_c}
\end{subfigure}
\vspace{-2mm}

\caption{ANSI~C12.22 application-layer behavior after CATA session establishment.}
\label{fig:c1222_app}
\vspace{-5mm}
\end{figure*}

To further evaluate the proposed framework in the context of an existing utility communication protocol, we integrated the CATA framework, together with its authenticated key establishment protocol, into the ANSI~C12.22 communication protocol and executed representative read operations for Table~1 (Manufacturer ID), Table~23 (Energy Registers), Table~27 (Present Values), and Table~28 (Phase Detail). The evaluation is conducted on the server side only. Fig.~\ref{fig:c1222_app}(a) reports the response sizes associated with these table exchanges. In the encrypted case, the only variable component is the application payload, while the secure-session layer introduces a fixed overhead of 61~B in all four scenarios. Concretely, the prototype produces plaintext payloads of 22~B, 42~B, 36~B, and 29~B for Tables~1, 23, 27, and 28, respectively, which, after encryption, increase to 83~B, 103~B, 97~B, and 90~B, respectively.

Fig.~\ref{fig:c1222_app}(b) shows that the protected ANSI~C12.22 read path remains nearly flat across the representative tables, requiring only 0.00218--0.00219~ms per read. This indicates that for the evaluated table types, the protected request/response processing cost is small and largely insensitive to the specific table being accessed. Fig.~\ref{fig:c1222_app}(c) summarizes the timing across the framework modes. The mean handshake-only costs are 0.28554~ms in \textsf{Resume}, 0.62367~ms in \textsf{Full}, and 0.71131~ms in \textsf{Recovery}, while the corresponding total execution times are 0.29429~ms, 0.63249~ms, and 0.72022~ms, respectively. In general, execution time remains dominated by session establishment, with the additional ANSI~C12.22 exchange contributing only a small increment beyond baseline handshake.

%%%%%%%%%%%%%%%%%%%%%%%%%%%%%%%%%%%%%%%%%%%%%%%%%%%%%%%%%%%%%%%%%%%%%%%%%%%%%%%%%%%%%%%
\vspace{-3mm}
\section{Conclusion}\label{sec:conclusion}
\vspace{-1mm}
This paper presents the CATA framework for authenticated key establishment in smart grid systems. The server assigns each \(SGN_i\) a trust score based on observed evidence and selects one of four operating modes, so the trust score sets both the cost of each session and the credential the node must prove. The security analysis shows that the CATA handshake provides mutual authentication, AKE security, forward secrecy, replay resistance, and transcript/mode binding. It also shows that, in \(\mathsf{Recovery}\) mode, an attacker who holds only the standard long-term identity credential cannot impersonate the node. In our experiments, local processing times were 0.415 ms/1.697 ms for \(\mathsf{Resume}\), 1.021 ms/4.412 ms for \(\mathsf{Full}\), and 1.774 ms/4.737 ms for \(\mathsf{Recovery}\) on the server and \(SGN_i\), with communication overheads of 662 B, 807 B, and 955 B, respectively. Thus, \(\mathsf{Resume}\) has the lowest computation and communication cost, while \(\mathsf{Recovery}\) costs the most because it verifies an additional credential and a platform claim. The deployment-level analysis shows that CATA lowers the average SGN cost compared with an always-full policy whenever \(\mathsf{Resume}\) sessions exceed 12\% of \(\mathsf{Recovery}\) sessions, with a 46.3\% reduction under normal operation. Integration with the ANSI~C12.22 protocol shows that CATA can run over an existing utility application protocol.

Future work will include testing the framework at larger deployment scales, adjusting thresholds based on operational data, and integrating hardware attestation and remediation workflows more effectively in \(\mathsf{Recovery}\) mode.

\vspace{-3mm}
\bibliographystyle{ieeetr}
\bibliography{references}

%%%%%%%%%%%%%%%%%%%%%%%%%%%%%%%%%%%%%%%%%%%%%%%%%%%%%%%%%%%%%%%%%%%%%%%%%%%%%%%%
\end{document}